\documentclass[11pt,letterpaper]{article}

\usepackage{graphicx}
\usepackage{amsfonts}
\usepackage{amsmath}
\usepackage{amsthm}
\usepackage{amssymb}
\usepackage{url}
\usepackage{subfig}
\usepackage[colorlinks=true,citecolor=black,linkcolor=black,urlcolor=blue]{hyperref}
\usepackage{fullpage}
\usepackage{xcolor}
\allowdisplaybreaks

\newtheorem{theorem}{Theorem}[section]
\newtheorem{proposition}[theorem]{Proposition}
\newtheorem{lemma}[theorem]{Lemma}

\newtheoremstyle{claim}
{\topsep}
{\topsep}
{}
{}
{\itshape}
{}
{.5em}
{\thmname{#1}\thmnumber{ #2}\thmnote{ (#3)}:}
\theoremstyle{claim}

\title{Algorithmic Distance Problems in Token Graphs}

\author{
    Ruy Fabila-Monroy
    \thanks{Departamento de Matem\'aticas, CINVESTAV.} \footnote{\tt{ruyfabila@math.cinvestav.edu.mx}}    
    \and Sergio Gerardo G\'omez-Galicia\footnotemark[1] \footnote{\texttt{sgomez@math.cinvestav.mx}} 
    \and
	Pablo P\'erez-Lantero\thanks{Universidad de Santiago de Chile (USACH), Facultad de Ciencia, Departamento de Matem\'atica y Ciencia de la Computaci\'on, Chile {\tt pablo.perez.l@usach.cl}.}
	\and
	Ana Trujillo-Negrete \thanks{Instituto de Matem\'aticas, UNAM, Mexico.
\texttt{atrujillo@im.unam.mx}}
}

\begin{document}

\maketitle

\begin{abstract}
Let $G$ be a connected graph on $n$ vertices and $m$ edges. The $k$-token graph of $G$ is the
graph, $F_k(G)$, whose vertices are the $k$-subsets of vertices of $G$,  two of
them being adjacent whenever their symmetric difference is an edge of $G$.
In this paper we study two algorithmic distance problems on token graphs. The input to both problems consists $G$
and $k$. In the \emph{furthest vertex problem} we are also given a
vertex $A$ of $F_k(G)$, and we must find a vertex of $F_k(G)$ at maximum
distance from $A$. In the \emph{diameter problem} we must find two vertices of
$F_k(G)$ at maximum distance from each other.
For fixed \(k\), we obtain an $O(k(n+m)+n^{\lfloor k/2\rfloor}\log^{k-1}n)$-time algorithm for the furthest vertex problem, and prove that the diameter problem is NP-hard. When $G$ is a tree, we solve the furthest vertex problem in $O(nk^2)$ time and
the diameter problem in $O(nk^4)$ time.
\end{abstract}

\section{Introduction}

\begin{figure}[h]
	\centering
	\includegraphics[scale=0.9,page=1]{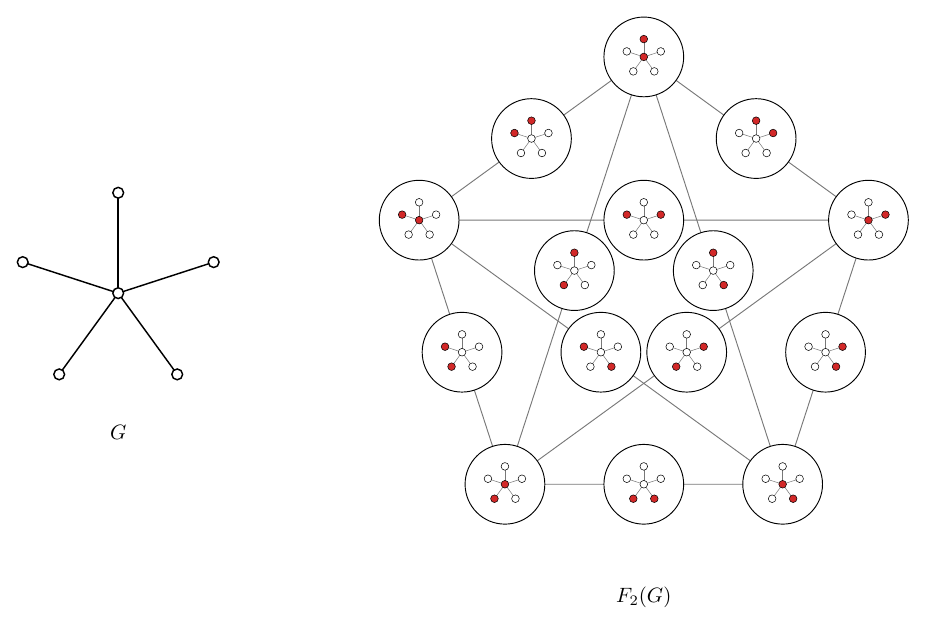}
	\caption{\small{The star graph $G$ on $6$ vertices and its $2$-token graph $F_2(G)$. Two configurations are adjacent if one is obtained from the other by sliding a token along an edge of $G$ to an unoccupied vertex.}}
	\label{fig:token-graph}
\end{figure}

Let $G$ be a connected graph on $n$ vertices and $m$ edges. For an
integer $1\le k<n$, the \emph{$k$-token graph} of $G$ is the graph, $F_k(G)$,
whose vertices are the $k$-subsets of vertices of $G$, two of them being
adjacent whenever their symmetric difference is an edge of
$G$~\cite{fabila2012token}. Figure~\ref{fig:token-graph} shows $F_2(G)$ when
$G$ is the star on $6$ vertices. Noting that $A\mapsto V(G)\setminus A$ is an
isomorphism between $F_k(G)$ and $F_{n-k}(G)$, we assume throughout that
$k\le n/2$.
For a positive integer $N$, we write $[N]:=\{1,\ldots,N\}$ and
$[N]^*:=\{0,1,\ldots,N\}$. Throughout, $A$ and $B$ denote vertices of $F_k(G)$.

Token graphs are a simple model for network configurations~\cite{fabila2012token}.
Suppose that $G$ represents a network, and that $k$ indistinguishable tokens are
placed on $k$ distinct nodes of it; the tokens may represent packages in a
communication network, buses in a transportation network, or the spread of a
rumor in a social network. At any moment a token may move along an edge to a
neighboring node, provided that this node holds no token; that is, the token
\emph{slides} along the edge. Two configurations are neighbors if one is
obtained from the other by sliding exactly one token. The vertices of $F_k(G)$
are precisely these configurations, and its edges join neighboring
configurations.

This way of moving tokens is known as the \emph{token sliding model}. It has
been studied mostly when the tokens are required to form, at all times, a
special vertex subset, such as an independent
set~\cite{belmonte2021token,demaine2015linear,lokshtanov2018complexity}, ..., a
dominating set~\cite{joffard2020graph,ouvrard2021}, or a vertex
cover~\cite{mouawad2018vertex}; the resulting configuration graph is the
subgraph of $F_k(G)$ induced by the special $k$-subsets. Token graphs also arise
from the \emph{token swapping
model}~\cite{biniaz2023token,bonnet2018complexity,yamanaka2018swapping}, in
which every vertex of $G$ holds a token, and a move swaps the tokens at the two
endpoints of an edge. In its colored version~\cite{yamanaka2018swapping}, each
token has one of $c\ge 2$ colors, a configuration consists of the color at
each vertex, and only tokens of different colors may be swapped. When $c=2$,
with $k$ red and $n-k$ blue tokens, the configuration graph is $F_k(G)$; the red
tokens mark the occupied vertices.

The combinatorial properties of token graphs have been studied extensively;
among them, their connectivity, diameter and chromatic
number~\cite{fabila2012token,leanos2018connectivity}, edge
connectivity~\cite{leanos2021edge}, regularity and
planarity~\cite{carballosa2017regularity}, Laplacian
spectrum~\cite{dalfo2021laplacian}, and two algebras associated with
them~\cite{reyes2024two}. Much less is known about algorithmic problems on
token graphs; see~\cite{alejandro2026maxcut} for a recent example.

Every algorithmic problem on $F_k(G)$ can be solved by constructing $F_k(G)$
explicitly and running a standard graph algorithm on it. However, $F_k(G)$ has
$\binom{n}{k}$ vertices and $\binom{n-2}{k-1}m$ edges~\cite{fabila2012token};
this is superpolynomial in $n$ when $k$ grows with $n$, and exponential when
$k=n/2$. Consider, for example, the problem of finding a shortest path between
two vertices $A$ and $B$ of $F_k(G)$; that is, of moving the tokens from $A$ to
$B$ with the minimum number of
slides~\cite{belmonte2021token,biniaz2023token,bonnet2018complexity,van2013complexity,yamanaka2019sequentially,yamanaka2018swapping}.
Breadth-first search on $F_k(G)$ solves it in $O(n^{k-1}m)$ time. Without
constructing $F_k(G)$, it can be solved in $O(n^3)$ time, independently of
$k$~\cite{van2013complexity,yamanaka2018swapping}, by computing a
minimum-weight perfect matching between $A$ and $B$.

Let $H_{A,B}$ be the complete
bipartite graph with one part a copy of $A$ and the other a copy of $B$, in
which the edge between the copies of $a\in A$ and $b\in B$ has weight equal to
the distance, $d_G(a,b)$, from $a$ to $b$ in $G$.

\begin{lemma}[\cite{van2013complexity,yamanaka2018swapping}]\label{lem:distance-matching}
The distance $d(A,B)$ between $A$ and $B$ in $F_k(G)$ is the minimum weight of a
perfect matching of $H_{A,B}$. It can be computed in $O(n^3)$ time.
\end{lemma}

It is worth noting that the computation of $d(A,B)$ for fixed sets $A$ and $B$ is also a special case of the earth mover distance, the 1-Wasserstein distance, or the Monge--Kantorovich distance, in graph metrics~\cite{mcgregor2013sketching,mendivil2017computing,takezawa2021supervised,yamada2022approximating}.

In this paper we study the following two algorithmic problems on token graphs;
in both, $G$ and $k$ are given.
\begin{itemize}
	\item In the \emph{furthest vertex problem} we are also given a vertex $A$ of
	$F_k(G)$, and we must find a vertex $B$ of $F_k(G)$ maximizing $d(A,B)$.
	\item In the \emph{diameter problem} we must find two vertices $A$ and $B$ of
	$F_k(G)$ maximizing $d(A,B)$.
\end{itemize}

\section{Furthest vertex}

Throughout this section, let $A:=\{a_1,\ldots,a_k\}$ be a fixed vertex of
$F_k(G)$. We assign to each vertex $v$ of $G$ the vector
$(d_G(v,a_1),\ldots,d_G(v,a_k))\in\mathbb{R}^k$ of its distances to the vertices
of $A$; its $i$-th coordinate is the number of slides needed to move a token
from $a_i$ to $v$. To avoid degeneracies, we perturb these vectors slightly. Fix
pairwise distinct real numbers $\varepsilon_v\in(0,1/k)$, $v\in V(G)$, and let
\[
p_v:=(d_G(v,a_1),\ldots,d_G(v,a_k))+\varepsilon_v(1,\ldots,1).
\]
Let $P_A:=\{p_v:v\in V(G)\}$. For a point $p\in\mathbb{R}^k$, we denote
by $x_i(p)$ its $i$-th coordinate. We say that a set of points of
$\mathbb{R}^k$ is in \emph{coordinate-general position} if no two of its points
have the same $i$-th coordinate, for any $i\in[k]$. Since distances in $G$ are
integers, and the $\varepsilon_v$ are pairwise distinct and smaller than $1$, we
have $x_i(p_u)\neq x_i(p_v)$ for every $i\in[k]$ and every two distinct vertices
$u$ and $v$ of $G$; thus $P_A$ consists of $n$ points in coordinate-general
position.

For a set $R$ of $k$ points of $\mathbb{R}^k$, let
\begin{equation}\label{eq:cost}
\operatorname{cost}(R):=\min_{\varphi}\sum_{i=1}^{k}x_i(\varphi(i)),
\end{equation}
where the minimum is taken over all bijections $\varphi\colon[k]\to R$.
Let $p(B):=\{p_v:v\in B\}$. Every bijection
$\varphi\colon[k]\to p(B)$ corresponds to the perfect matching of $H_{A,B}$ that
matches $a_i$ to the vertex $v$ with $\varphi(i)=p_v$, and
$\sum_{i=1}^k x_i(\varphi(i))$ is the weight of this matching plus
$\sum_{v\in B}\varepsilon_v$. Therefore, by Lemma~\ref{lem:distance-matching},
\[
\operatorname{cost}(p(B))=d(A,B)+\sum_{v\in B}\varepsilon_v,
\qquad\text{and so}\qquad
d(A,B)\le\operatorname{cost}(p(B))<d(A,B)+1.
\]

Since distances in $F_k(G)$ are integers, if $p(B)$ has maximum cost among the
$k$-subsets of $P_A$, then $B$ is a vertex of $F_k(G)$ furthest from $A$. Thus, the furthest vertex problem reduces to the following geometric
problem, which we call the \textsc{Max-F-Subset} problem: given a set $P$ of
$n\ge k$ points of $\mathbb{R}^k$ in coordinate-general position, find a
$k$-subset of $P$ of maximum cost, where the cost is given by~\eqref{eq:cost}.
In what follows,
\begin{itemize}
 \item $P$ is a set of $n$ points of $\mathbb{R}^k$ in
coordinate-general position, and
\item $S$ is a solution of the
\textsc{Max-F-Subset} problem for $P$.
\end{itemize}
We write $S=:\{s_1,\ldots,s_k\}$ so that
\[
\operatorname{cost}(S)=\sum_{i=1}^{k}x_i(s_i).
\]

Given two points $p,q\in\mathbb{R}^k$, we say that $q$ {\em dominates} $p$, or that $p$ is {\em dominated by} $q$, if $x_i(p)<x_i(q)$ for all coordinates $i\in[k]$.
We denote this by $p\prec q$.

For a point \(u=(u_1,u_2,\ldots,u_k)\in\mathbb{R}^k\), let
\[
Q(u):=\{z\in\mathbb{R}^k\mid u_i\le x_i(z),\ i\in[k]\}.
\]
For a set $T$ of points of $P$, let
\[m(T):=(m_1,m_2,\ldots,m_k)\in\mathbb{R}^k,\]
where $m_j=\min\{x_j(p)\mid p\in T\}$.

\begin{lemma}\label{lem:nodom}
There is no \(q\in P\setminus S\) such that \(m(S)\prec q\).
\end{lemma}
\begin{proof}
Suppose, for a contradiction, that there exists \(q\in P\setminus S\) such that
\(m(S)\prec q\). We show that there exists a point $s^\star\in S$ such that replacing $s^\star$ by
$q$ strictly increases the cost, contradicting the optimality of $S$.
Since the assignment polytope is integral
(by the Birkhoff--von Neumann theorem; see,
e.g.,~\cite[Chapter~18]{schrijver2003}), \(\operatorname{cost}(S)\) is the value of the linear
program

\[
\begin{aligned}
\min \quad &
\sum_{s\in S}\sum_{i=1}^k x_i(s)z_{s,i}\\
\text{subject to}\quad &
\sum_{i=1}^k z_{s,i}=1
&& (s\in S),\\
&
\sum_{s\in S} z_{s,i}=1
&& (i\in[k]),\\
&
z_{s,i}\geq 0
&& (s\in S,\ i\in[k]).
\end{aligned}
\]

Its dual is
\[
\begin{aligned}
\max \quad &
\sum_{s\in S}\alpha_s+\sum_{i=1}^k\beta_i\\
\text{subject to}\quad &
\alpha_s+\beta_i\leq x_i(s)
&& (s\in S,\ i\in[k]).
\end{aligned}
\]
Let \((\alpha,\beta)\) be an optimal dual solution. By strong duality,
\[
\operatorname{cost}(S)=\sum_{s\in S}\alpha_s+\sum_{i=1}^k\beta_i.
\]

Choose \(s^\star\in S\) such that
\[
\alpha_{s^\star}=\min_{s\in S}\alpha_s.
\]
For each \(i\in[k]\), choose \(t_i\in S\) such that
\[
x_i(t_i)=m_i(S).
\]
By dual feasibility,
\[
\alpha_{t_i}+\beta_i\le x_i(t_i)=m_i(S).
\]
Since \(\alpha_{s^\star}\le \alpha_{t_i}\), we obtain
\[
\alpha_{s^\star}\le m_i(S)-\beta_i.
\]
Since \(m(S)\prec q\), we have that \(m_i(S)<x_i(q)\) for every \(i\in[k]\).
Therefore,
\[
\alpha_{s^\star}<x_i(q)-\beta_i
\qquad
\text{for every } i\in[k].
\]
Define
\[
\alpha_q=\min_{i\in[k]}\{x_i(q)-\beta_i\}.
\]
Then
\[
\alpha_q>\alpha_{s^\star}.
\]

Let
\[
S'=(S\setminus\{s^\star\})\cup\{q\}.
\]
Use the same values \(\beta_i\), the same values \(\alpha_s\) for
\(s\in S\setminus\{s^\star\}\), and use \(\alpha_q\) for \(q\). These dual
variables are feasible for the assignment problem defining
\(\operatorname{cost}(S')\), because by definition
\[
\alpha_q+\beta_i\le x_i(q)
\qquad
\text{for every } i\in[k].
\]
Therefore, by weak duality,
\[
\operatorname{cost}(S')
\ge
\sum_{s\in S\setminus\{s^\star\}}\alpha_s+\alpha_q+\sum_{i=1}^k\beta_i.
\]
Using the expression for \(\operatorname{cost}(S)\), this becomes
\[
\operatorname{cost}(S')
\ge
\operatorname{cost}(S)-\alpha_{s^\star}+\alpha_q
>
\operatorname{cost}(S);
\]
 this contradcits the fact that \(S\) is a solution
to the \textsc{Max-F-Subset} problem.
\end{proof}

For a nonempty $R\subseteq P$, we say that $R$ is an \emph{orthant set} if
$R=P\cap Q(u)$ for some $u\in\mathbb{R}^k$; note that
$R=P\cap Q(m(R))$. We denote by $\mathcal{Q}_j$ the family of orthant sets of
cardinality $j$.
Clearly $S\subseteq P\cap Q(m(S))$. If $q\in P\setminus S$, then by
Lemma~\ref{lem:nodom} we have $x_i(q)\le m_i(S)$ for some $i\in[k]$; since
$m_i(S)=x_i(s)$ for some $s\in S$, coordinate-general position gives
$x_i(q)<m_i(S)$, and so $q\notin Q(m(S))$. Therefore $S=P\cap Q(m(S))$; that
is,
\begin{equation}\label{eq:orthant-set}
S\in\mathcal{Q}_k.
\end{equation}
Hence a solution of the \textsc{Max-F-Subset} problem can be found by computing the cost of every set in $\mathcal{Q}_k$.
We now show that $|\mathcal{Q}_k|=O(n^{\lfloor k/2\rfloor})$ for fixed $k$, and
that $\mathcal{Q}_k$ can be enumerated in $O(n^{\lfloor k/2\rfloor}\log^{k-1}n)$
time.

Let $R$ be an orthant set with $j$ points, and let $u=m(R)$. By coordinate-general position, for each $i\in[k]$ there is a unique $\sigma_R(i)\in R$ with $x_i(\sigma_R(i))=u_i$; we say that $\sigma_R(i)$ \emph{supports} the $i$-th facet of $Q(u)$. A point of $R$ may support several facets, and a point supporting none lies in the interior of $Q(u)$. We say that $R$ is \emph{reduced} if every point of $R$ that supports a facet
supports at least two. Since each facet is supported by exactly one point, at
most $\lfloor k/2\rfloor$ points of a reduced set support a facet; that is, if
$R$ is reduced, then the set $\sigma_R([k])$ of points of $R$ supporting a facet
satisfies
\begin{equation}\label{eq:reduced}
|\sigma_R([k])|\le\lfloor k/2\rfloor.
\end{equation}

Suppose now that $j\ge 2$ and that some $t\in R$ supports exactly one facet, say the $i$-th. The \emph{$i$-shift} of $R$ is the set $R\setminus\{t\}$.

\begin{lemma}\label{lem:shift}
Let $R'=R\setminus\{t\}$ be the $i$-shift of $R$, and let $u'=m(R')$. Then $R'$
is an orthant set, $u'_l=u_l$ for every $l\neq i$, and $t$ is the point of $P$
maximizing $x_i$ among the points $q\in P$ with
\begin{equation}\label{eq:reverse}
x_i(q)<u'_i
\qquad\text{and}\qquad
x_l(q)\ge u'_l \ \text{ for every } l\neq i .
\end{equation}
\end{lemma}
\begin{proof}
For $l\neq i$ the point $\sigma_R(l)$ lies in $R'$, so $u'_l=u_l$; and
$u'_i>u_i$, since $t$ is the only point of $R$ with $x_i=u_i$. Hence
$Q(u')\subseteq Q(u)$, and $P\cap Q(u')$ consists of the points of $R$ with
$x_i\ge u'_i$, which is $R'$. Finally, $t$ satisfies~\eqref{eq:reverse}, and
a point $q\in P$ satisfying~\eqref{eq:reverse} with $x_i(q)>x_i(t)=u_i$ would
lie in $P\cap Q(u)=R$, hence in $R'$, contradicting $x_i(q)<u'_i$.
\end{proof}

By Lemma~\ref{lem:shift}, starting from any $R\in\mathcal{Q}_k$ and applying shifts as long as some point supports exactly one facet, we reach after $r\le k-1$ shifts, in directions $i_1,\ldots,i_r$, a reduced orthant set $R_0$. By the last claim of Lemma~\ref{lem:shift}, $R$ is determined by $R_0$ and the
sequence of directions $i_1,\ldots,i_r$; it is recovered from $R_0$ by adding,
for $i=i_r,\ldots,i_1$ in this order, the point maximizing $x_i$ subject
to~\eqref{eq:reverse}. A reduced orthant set $R_0$ is determined by its apex,
and its apex is $m(\sigma_{R_0}([k]))$, since for every $i$ the point of $R_0$
minimizing $x_i$ lies in $\sigma_{R_0}([k])$. By~\eqref{eq:reduced}, there are
$O(n^{\lfloor k/2\rfloor})$ choices for $\sigma_{R_0}([k])$, and there are
$\sum_{r=0}^{k-1}k^r<k^k$ sequences of at most $k-1$ directions. Therefore, for fixed $k$,
\[
|\mathcal{Q}_k|=O(k^k n^{\lfloor k/2\rfloor})=O(n^{\lfloor k/2\rfloor}).
\]

This argument adapts the one of Kaplan et al.~\cite[Section~3]{kaplan2008},
who consider orthant sets $R$ such that $Q(m(R))$ contains no point of $P$ in
its interior. Their setting does not cover ours, since $Q(m(S))$ may contain
points of $S$ in its interior. Consider, for instance, the tree with a vertex
$z$ and three paths $zu_jw_ja_j$, $j=1,2,3$, hanging from it, with $k=3$ and
$A=\{a_1,a_2,a_3\}$. The configurations furthest from $A$ are the three paths;
for $B=\{u_1,w_1,a_1\}$ we get, ignoring the perturbation,
$S=\{(2,4,4),(1,5,5),(0,6,6)\}$ and $m(S)=(0,4,4)$, so $p_{w_1}=(1,5,5)$ lies
in the interior of $Q(m(S))$. What makes the argument go through is that
Lemma~\ref{lem:shift} and the recovery of $R$ from $R_0$ use only that
$R=P\cap Q(m(R))$, and not that the interior of $Q(m(R))$ is empty. In this
example $S$ reduces to $\{p_{u_1}\}$ by two $1$-shifts, so a direction may be
used more than once.

The proof is constructive, and gives the following algorithm. As a preprocessing step, we build a range tree over $P$ in $O(n\log^{k-1}n)$ time and space~\cite{willard1985,chazelle1988}; it answers orthogonal range counting and reporting queries, and range maximum queries on a prescribed coordinate, in $O(\log^{k-1}n)$ time each (plus the output size for reporting). We then iterate over all subsets $T\subseteq P$ with $|T|\le\lfloor k/2\rfloor$, and let $u=m(T)$; note that $u=m(P\cap Q(u))$. For each such $u$ and each word $i_r\cdots i_1$ of at most $k-1$ directions, we apply the $r$ reverse shifts: at each step we find, with one range maximum query, the point $t$ maximizing $x_i$ subject to \eqref{eq:reverse}, and replace $u_i$ by $x_i(t)$. For each apex $u$ so produced we count $|P\cap Q(u)|$ with one range counting query; if the count equals $k$, we report the $k$ points, obtaining a set $R\in\mathcal{Q}_k$, and compute $\operatorname{cost}(R)$ by solving the corresponding $k\times k$ assignment problem in $O(k^3)=O(1)$ time. We return a set of maximum cost. By~\eqref{eq:orthant-set}, $S$ is among the sets produced. There are $O(n^{\lfloor k/2\rfloor})$ apexes, each processed in $O(\log^{k-1} n)$ time, and $P_A$ is obtained from $G$ by $k$ breadth-first searches in $O(k(n+m))$ time. We have proved the following.

\begin{theorem}\label{thm:furthest}
For every fixed \(k\), the {\sc Max-F-Subset} problem can be solved in $O(n^{\lfloor k/2 \rfloor}\log^{k-1}n)$ time, and hence the furthest vertex problem can be solved in $O(k(n+m)+n^{\lfloor k/2 \rfloor}\log^{k-1}n)$ time.
\end{theorem}

\section{Diameter}

In this section we show that the diameter problem is NP-hard.
We reduce from the \textsc{Balanced Biclique} problem. Two disjoint
sets $X$ and $Y$ of $k$ vertices of a graph form a \emph{balanced biclique} of
size $k$ if every vertex of $X$ is adjacent to every vertex of $Y$. The
\textsc{Balanced Biclique} problem asks whether a given bipartite graph has a
balanced biclique of a given size; it is NP-complete~\cite[GT24]{garey2002}.

\begin{theorem}\label{theo:diameter-hard}
The diameter problem is NP-hard.
\end{theorem}
\begin{proof}
Let $G_0$ be a bipartite graph, and let $k$ be a positive integer. We may
assume that $2k\le|V(G_0)|$, since otherwise $G_0$ has no balanced biclique of
size $k$. Let $G$ be the graph obtained from the complement of $G_0$ by adding a
new vertex $z$ adjacent to every vertex of $G_0$. Thus, $G$ is connected and
$k\le|V(G)|/2$. We show that
$F_k(G)$ has diameter $2k$ if and only if $G_0$ has a balanced biclique of size
$k$.

Any two vertices of $G$ are at distance at most $2$, since $z$ is adjacent to
every other vertex; and two distinct vertices in $V(G)\setminus \{z\}$ are at distance $2$ in
$G$ if and only if they are adjacent in $G_0$. By Lemma~\ref{lem:distance-matching}, $d(A,B)\le 2k$. If some $a\in A$
and $b\in B$ satisfy $d_G(a,b)\le 1$, then a perfect matching of $H_{A,B}$ that
matches $a$ to $b$ has weight at most $2k-1$, and so $d(A,B)\le 2k-1$. Otherwise
every perfect matching of $H_{A,B}$ has weight $2k$, and $d(A,B)=2k$. Therefore
$d(A,B)=2k$ if and only if $d_G(a,b)=2$ for every $a\in A$ and every
$b\in B$; since $d_G(v,v)=0$ and $z$ is adjacent to every other vertex, this
holds if and only if $A$ and $B$ form a balanced biclique of size $k$ in $G_0$.
\end{proof}

\section{Trees}
Throughout this section, $G$ is a tree. We show that in this case the furthest
vertex and diameter problems can be solved in polynomial time. We fix an arbitrary root \(r\). For each
vertex \(v\in V(G)\), let \(T_v\) denote the subtree rooted at \(v\); in particular,
\(T_r=G\). For an edge $e$ joining a vertex $v$ to its parent, let $V_e:=V(T_v)$; this is
the vertex set of the component of $G-e$ not containing $r$.

The following formula for distances in $F_k(G)$ is the basis of our
algorithms. It is known in the context of the earth mover's distance on
trees~\cite{mcgregor2013sketching,mendivil2017computing,takezawa2021supervised,yamada2022approximating};
we include a proof for completeness.

\begin{proposition}\label{prop:edges-contrib}
\begin{equation}\label{eq1}
	d(A,B) ~=~ \sum_{e\in E(G)}\bigl||A\cap V_e|-|B\cap V_e|\bigr|.
\end{equation}
\end{proposition}
\begin{proof}
Let $M$ be a minimum-weight perfect matching of $H_{A,B}$; by Lemma~\ref{lem:distance-matching}, its weight is $d(A,B)$. Let $e$ be an edge of $G$, and assume, without loss of generality, that $|A\cap V_e|\ge |B\cap V_e|$. Then at least $|A\cap V_e|-|B\cap V_e|$ vertices of $A\cap V_e$ are matched in $M$ to vertices of $B\setminus V_e$. Since every path from a vertex of $A\cap V_e$ to a vertex of $B\setminus V_e$ uses $e$, the edge $e$ contributes at least $\bigl||A\cap V_e|-|B\cap V_e|\bigr|$ to the weight of $M$.

On the other hand, $e$ contributes exactly
$\bigl||A\cap V_e|-|B\cap V_e|\bigr|$ to the weight of $M$. Otherwise, $M$
contains pairs $ab$ and $a'b'$ with $a,b'\in V_e$ and $a',b\notin V_e$. Let
$e=xy$ with $x\in V_e$. Replacing these pairs by $ab'$ and $a'b$ decreases the
weight of $M$ by at least $2$, since
\[
d_G(a,b')+d_G(a',b)\le d_G(a,x)+d_G(x,b')+d_G(a',y)+d_G(y,b)=d_G(a,b)+d_G(a',b')-2;
\]
this contradicts the minimality of $M$.
\end{proof}

\subsection{Furthest vertex}\label{sec:tree-furthest}

Fix $A \in V(F_k(G))$. By~\eqref{eq1}, a vertex $B$ of $F_k(G)$ is furthest from $A$ if it
maximizes $\sum_{e\in E(G)}\bigl||A\cap V_e|-|B\cap V_e|\bigr|$; we find such a
vertex using dynamic programming.

In linear time, we can compute the numbers \[\alpha(v):=|A\cap V(T_v)| \textrm{ and } n_v:=|V(T_v)|\] for all vertices $v \in V(G)$. For a vertex $v \in V(G)$ and $j\in[k]^*$, let
\[
D_v[j]:=\max_{\substack{Y\subseteq V(T_v)\\ |Y|=j}}\ \sum_{e\in E(T_v)}\bigl||A\cap V_e|-|Y\cap V_e|\bigr|.
\] That is, $D_v[j]$ is the largest possible contribution of the edges of $T_v$ to~\eqref{eq1} when $j$ vertices of $B$ lie in $T_v$.

Our objective is to compute $D_r[k]$. Let $v$ be a non-leaf vertex with children $v_1,v_2,\ldots,v_m$. For each $t\in[m]$, let
\[
E_v^t:=E(T_{v_1})\cup E(T_{v_2})\cup\dots\cup E(T_{v_t})
\cup \{vv_\ell:\ell\in[t]\}.
\]
Let
\[
D_v[j,t]:=\max_{\substack{Y\subseteq V(T_{v_1})\cup\cdots\cup V(T_{v_t})\\ |Y|=j}}\ \sum_{e\in E_v^t}\bigl||A\cap V_e|-|Y\cap V_e|\bigr|.
\]
That is, $D_v[j,t]$ is the largest possible contribution of the edges of $E_v^t$ to~\eqref{eq1} when $j$ vertices of $B$ lie in the first $t$ child subtrees of $v$.

If $v$ is a leaf, then
\[
\renewcommand{\arraystretch}{1.4}
	D_v[j] ~=~ \left\{
		\begin{array}{ll}
			0 & \text{if } j\in\{0,1\},\\
			-\infty & \text{otherwise}.
		\end{array}
	\right.
\]

If $v$ is not a leaf, then
\[
\renewcommand{\arraystretch}{1.4}
	D_v[j] ~=~ \left\{
		\begin{array}{ll}
			D_v[0,m] & \text{if } j=0,\\
			\max\{D_v[j-1,m],D_v[j,m]\} & \text{if } 1\le j<n_v,\\
			D_v[j-1,m] & \text{if } j=n_v,\\
			-\infty & \text{if } j>n_v,
		\end{array}
	\right.
\]
where the term $D_v[j-1,m]$ corresponds to $v\in B$, and the term $D_v[j,m]$ to
$v\notin B$. For $t\in[m]$, we have
\[
\renewcommand{\arraystretch}{1.4}
	D_v[j,t] ~=~ \left\{
		\begin{array}{ll}
			|\alpha(v_1)-j| + D_{v_1}[j]  & \text{if } t=1,\\
			\max\{D_v[j-q,t-1]+|\alpha(v_t)-q|+D_{v_t}[q]\mid q=0,1,\ldots,\min\{j,n_{v_t}\}\} & \text{if } t>1.
		\end{array}
	\right.
\]
The recurrence for $D_v[j,t]$ follows by distinguishing the number $q$ of
vertices of $B$ in $T_{v_t}$. Since $V_{vv_t}=V(T_{v_t})$, the edge $vv_t$
contributes $|\alpha(v_t)-q|$, the edges of $T_{v_t}$ contribute at most
$D_{v_t}[q]$, and the remaining edges of $E_v^t$ contribute at most
$D_v[j-q,t-1]$. When $t=1$, all $j$ vertices lie in $T_{v_1}$.

\begin{theorem}
If $G$ is a tree, then the furthest vertex problem can be solved in $O(nk^2)$ time and $O(nk)$ space.
\end{theorem}

\begin{proof}
 Each entry $D_v[j,t]$ can be charged to the edge $vv_t$ of $G$, and each of the $n-1$ edges is charged $O(k)$ entries, since $j\le k$.
 Thus, the space is $O(nk)$. Since each entry can be computed in $O(k)$ time from other already computed entries, given that $q\le j\le k$, the running time is $O(nk^2)$.

Finally, to recover an optimal configuration $B$ that maximizes $d(A,B)$, we store, for every state $D_v[j,t]$, a value of $q$ attaining the maximum in the recurrence. Similarly, for every state $D_v[j]$, we store whether the optimum is obtained by placing a token at $v$ or by placing all $j$ tokens in the child subtrees. Starting from the state $D_r[k]$, we recursively follow these recorded choices. This determines how many vertices of $B$ belong to each child subtree and whether $v$ itself belongs to $B$. Consequently, an optimal set $B$ can be reconstructed by a backtracking procedure, and since each state is visited at most once under this procedure, determining an optimal configuration $B$ requires $O(nk)$ time; the result follows.
\end{proof}

\subsection{Diameter}

Applying the algorithm of Section~\ref{sec:tree-furthest} to every vertex $A$
of $F_k(G)$ solves the diameter problem in $O(\binom{n}{k}nk^2)$ time. We now
give an $O(nk^4)$-time algorithm. We first show that we may restrict to
disjoint pairs.

\begin{lemma}\label{lem:disjoint}
There exists an optimal solution $A,B$ to the diameter problem such that $A\cap B=\emptyset$.
\end{lemma}
\begin{proof}
Assume that $A\cap B\neq\emptyset$, and let $z\in A\cap B$. Since $k\le n/2$,
there exists a vertex $x\notin A\cup B$. Let \(P(z,x)\) denote the unique path
connecting \(z\) and \(x\). For each edge \(e\) of \(P(z,x)\), let \(C_e\) be the
component of \(G-e\) that contains \(z\).

For any edge \(e\), the value
\[
\bigl||A\cap V_e|-|B\cap V_e|\bigr|
\]
is unchanged if \(V_e\) is replaced by the other component of \(G-e\). Thus, for
the edges of \(P(z,x)\), we may compute the contribution using \(C_e\).

Assume, without loss of generality, that at least half of the edges \(e\) of
\(P(z,x)\) satisfy
\[
|A\cap C_e|-|B\cap C_e|\ge 0.
\]
Let
\[
A'=A
\qquad\text{and}\qquad
B'=(B\setminus\{z\})\cup\{x\}.
\]

The edges \(e\) not in \(P(z,x)\) are not affected, since \(z\) and \(x\) lie in
the same component of \(G-e\). For an edge \(e\) in \(P(z,x)\), we have
\[
|A'\cap C_e|=|A\cap C_e|
\qquad\text{and}\qquad
|B'\cap C_e|=|B\cap C_e|-1.
\]
If
\[
|A\cap C_e|-|B\cap C_e|\ge 0,
\]
then
\[
\bigl||A'\cap C_e|-|B'\cap C_e|\bigr|
=
\bigl||A\cap C_e|-|B\cap C_e|\bigr|+1.
\]
Otherwise,
\[
\bigl||A'\cap C_e|-|B'\cap C_e|\bigr|
=
\bigl||A\cap C_e|-|B\cap C_e|\bigr|-1.
\]
Since at least half of the edges of \(P(z,x)\) satisfy the first condition, we
get
\[
d(A',B')\ge d(A,B).
\]

The pair \(A',B'\) is also an optimal solution, with
\[
|A'\cap B'|=|A\cap B|-1.
\]
By applying this procedure iteratively, we obtain an optimal solution $A,B$
with $A\cap B=\emptyset$.
\end{proof}

By Lemma~\ref{lem:disjoint} and~\eqref{eq1}, the diameter of $F_k(G)$ is the
maximum of $\sum_{e\in E(G)}\bigl||A\cap V_e|-|B\cap V_e|\bigr|$ over all disjoint
vertices $A$ and $B$ of $F_k(G)$; we compute it using dynamic programming, as in
Section~\ref{sec:tree-furthest}. For a vertex $v$ and $i,j\in[k]^*$, let
\[
D_v[i,j]:=\max_{\substack{X,Y\subseteq V(T_v),\ X\cap Y=\emptyset\\ |X|=i,\ |Y|=j}}\ \sum_{e\in E(T_v)}\bigl||X\cap V_e|-|Y\cap V_e|\bigr|.
\]
That is, $D_v[i,j]$ is the largest possible contribution of the edges of $T_v$ to~\eqref{eq1} when $i$ vertices of $A$ and $j$ vertices of $B$ lie in $T_v$. Our objective is to compute \(D_r[k,k]\).

Let $v$ be a non-leaf vertex with children $v_1,v_2,\ldots,v_m$. For each $t\in[m]$, let
\[
D_v[i,j,t]:=\max_{\substack{X,Y\subseteq V(T_{v_1})\cup\cdots\cup V(T_{v_t}),\ X\cap Y=\emptyset\\ |X|=i,\ |Y|=j}}\ \sum_{e\in E_v^t}\bigl||X\cap V_e|-|Y\cap V_e|\bigr|,
\]
where $E_v^t$ is as in Section~\ref{sec:tree-furthest}. That is, $D_v[i,j,t]$ is the largest possible contribution of the edges of $E_v^t$ to~\eqref{eq1} when $i$ vertices of $A$ and $j$ vertices of $B$ lie in the first $t$ child subtrees of $v$.

If $v$ is a leaf, then
\[
\renewcommand{\arraystretch}{1.4}
	D_v[i,j] ~=~ \left\{
		\begin{array}{ll}
		 	0 & \text{if } i,j\in\{0,1\} \text{ and } i+j\le 1,\\
			-\infty & \text{otherwise}.
		\end{array}
	\right.
\]
If $v$ is not a leaf, then
\[
\renewcommand{\arraystretch}{1.4}
	D_v[i,j] ~=~ \left\{
		\begin{array}{ll}
			0 & \text{if } i=j=0,\\
			\max\{D_v[i-1,j,m],D_v[i,j-1,m],D_v[i,j,m]\}
			& \text{if } 1\le i+j\le n_v,\\
			-\infty & \text{if } i+j>n_v \text{ or } i <0  \text{ or } j <0,
		\end{array}
	\right.
\]
where the terms $D_v[i-1,j,m]$, $D_v[i,j-1,m]$ and $D_v[i,j,m]$ correspond to
$v\in A$, $v\in B$ and $v\notin A\cup B$, respectively. For $t\in[m]$, we have
\[
\renewcommand{\arraystretch}{1.4}
	D_v[i,j,t] ~=~ \left\{
		\begin{array}{ll}
			|i-j| + D_{v_1}[i,j]  & \text{if } t=1,\\
			\max\{D_v[i-p,j-q,t-1]+|p-q|+D_{v_t}[p,q]\mid p,q\ge 0,~p+q\le n_{v_t}\} & \text{if } t>1.
		\end{array}
	\right.
\]
Similarly, the recurrence for $D_v[i,j,t]$ follows by distinguishing the
numbers $p$ and $q$ of vertices of $A$ and of $B$ in $T_{v_t}$; the edge
$vv_t$ then contributes $|p-q|$.

\begin{theorem}
If $G$ is a tree, then the diameter problem can be solved in $O(nk^4)$ time and $O(nk^2)$ space.
\end{theorem}

\begin{proof}
 Each entry of the form $D_v[i,j,t]$ can be charged to the edge $vv_t$ of $G$, and each of the $n-1$ edges is charged $O(k^2)$ entries, since $i,j\le k$. Then, the space is $O(nk^2)$. Since each entry can be computed in $O(k^2)$ time from other already computed entries, given that $p\le i\le k$ and $q\le j\le k$, the running time is $O(nk^4)$.

We now explain how to recover optimal configurations $A$ and $B$ such that $d(A,B)$ is maximum. For every state $D_v[i,j,t]$, we store a pair $(p,q)$ attaining the maximum in the recurrence. This pair records that $p$ vertices of $A$ and $q$ vertices of $B$ are placed in the subtree $T_{v_t}$, while the remaining $i-p$ vertices of $A$ and $j-q$ vertices of $B$ are placed in the first $t-1$ child subtrees. Similarly, for every state $D_v[i,j]$, we store which of the three possibilities attains the maximum: placing $v$ in $A$, placing $v$ in $B$, or placing $v$ in neither set. Starting from the state $D_r[k,k]$, we follow these stored choices recursively. At a state $D_v[i,j]$, the stored decision determines whether $v$ belongs to $A$, to $B$, or to neither of them. It also determines the corresponding state $D_v[i',j',m]$ for the children of $v$. Then, at every partial state $D_v[i',j',t]$, the stored pair $(p,q)$ determines how many vertices of $A$ and $B$ lie in $T_{v_t}$
and how many lie in the preceding child subtrees. Repeating this procedure recursively reconstructs two disjoint vertices $A$ and $B$ of $F_k(G)$ attaining the value $D_r[k,k]$. Note that this backtracking procedure can be computed in $O(nk^2)$ time; the result follows.
\end{proof}

\bigskip

{\small

{\bf Funding:} {\em Ruy Fabila-Monroy}, {\em Sergio Gerardo G\'omez-Galicia}
and {\em Ana Trujillo-Negrete} are partially supported by SECIHTI grant
CBF-2025-I-2712. {\em Pablo P\'erez-Lantero} is supported by project DICYT
Regular 042632PL\_REG, Vicerrector\'ia de Investigaci\'on, Innovaci\'on y
Creaci\'on, USACH (Chile).

\bibliographystyle{abbrv}
\bibliography{refs}

}

\end{document}